\documentclass{article}
\usepackage{style}
\title{Output-sensitive quantum query complexity of calculating Pareto fronts in posets}
\author{Ivica Turkalj\thanks{\texttt{ivica.turkalj@itwm.fraunhofer.de}}}
\affil{Fraunhofer Institute for Industrial Mathematics ITWM}
\date{\today}

\begin{document}
\maketitle

\begin{abstract}
    In this paper, we establish a tight bound on the output-sensitive expected 
    quantum query complexity of finding
    all minimal elements in a finite partially ordered set (poset),
    generalizing the problem of computing the Pareto front in multicriteria optimization.
    Given oracle access to the partial order, we show that
    the bounded-error expected quantum query complexity
    of this problem is $\Theta(h\sqrt{N-h+1})$,
    where $N$ denotes the cardinality of the poset
    and $h$ the number of minimal elements.
    
    To establish the upper bound, we develop two quantum algorithms
    tailored to complementary output-size regimes.
    The first algorithm requires $O(N\sqrt{N-h+1})$ queries
    in the worst case and is particularly efficient
    when the number of minimal elements is large.
    The second algorithm requires $O(h\sqrt{N})$ queries
    in expectation and is particularly efficient
    when the number of minimal elements is small.
    By interleaving their executions, we obtain a single algorithm
    achieving the stated upper bound.
    Using Ambainis's adversary method, we establish 
    a matching lower bound.

    Further, we show that the same tight bound holds for 
    the seemingly simpler problems of
    counting the minimal elements and, 
    provided that $h<N$, 
    finding all minimal elements when $h$ is known in advance.

    We also show that the classical
    bounded-error expected query complexity of finding the Pareto front
    is $\Theta(Nh)$.
    Consequently, our quantum algorithm achieves a polynomial
    speedup by a factor of $\Theta(N/\sqrt{N-h+1})$.
    In particular, the speedup is of order at least $\sqrt{N}$
    for every $h$ and reaches order $N$
    whenever the number of nonminimal elements
    is bounded by a constant.
\end{abstract}

\section{Introduction}
\label{sec:intro}

Partially ordered sets arise naturally in numerous areas of mathematics and computer science, 
and the computation of their minimal elements
constitutes an important algorithmic problem. 

A prominent example is multicriteria optimization, 
where the set of minimal elements with respect to a 
partial order is referred to as the Pareto front.
Its elements represent optimal tradeoffs between conflicting objectives 
of an optimization problem \cite{Ehr05,ED18}. 

Although an optimization setting seems very natural for this type of problem,
the task of computing minimal elements also arises, 
for example, 
in computational algebra \cite{HH11}, 
where minimal elements with respect to 
divisibility yield irredundant generating sets of monomial ideals,
in combinatorics \cite{EG95}, 
where the enumeration of minimal hypergraph transversals amounts 
to identifying all minimal subsets (with respect to inclusion) of vertices that intersect every hyperedge
(a problem closely related to the dualization of monotone Boolean functions),
and in formal verification \cite{DR10}, 
where antichain-based algorithms exploit the fact that upward-closed sets 
of states can be represented entirely by their minimal elements, 
thereby reducing the amount of information that needs to be stored and processed.

As establishing lower bounds on computational 
complexity is generally a challenging task, 
a natural starting point is to study the problem in the query model, 
where complexity is measured in terms of the number of queries to the input rather 
than the total number of computational operations. 
In contrast to more general models of computation, 
the quantum query model benefits from a well-developed theory for establishing lower bounds.

For the problem of finding minimal elements, 
this leads to a model
in which an oracle provides access to the underlying partial order. 
The query complexity of an algorithm is then measured by the number of comparisons it performs. 

\subsubsection*{Related work}
From the perspective of classical computation,
\cite{clarkson1994} gave a deterministic algorithm that uses at most
$2Nh$ queries to the partial order.
The idea is to maintain a set of known minimal elements,
find a point that is not dominated by it,
and descend from this point into a new region 
not covered by the already known minimal elements.

The authors in \cite{DKMRV11} established a tight $\Theta(Nw)$
query bound, where $w$ is the width of the partial order, 
defined as the maximum number of pairwise
incomparable elements.
Since distinct minimal elements are necessarily incomparable,
we have $h \leq w$. 
However, the two parameters can differ
considerably.

In a different query model, 
early work in \cite{kung1975maxima} 
investigates the problem of finding the 
maximal elements of a finite set of vectors with respect to the 
coordinatewise partial order.
They established an upper bound of $O(N\log N)$ for dimensions $d=2,3$ 
and $O(N(\log N)^{d-2})$ for dimensions $d\geq 4$, 
as well as a lower bound of $\Omega(N\log N)$ for all $d\geq 2$. 
Subsequently, \cite{kirkpatrick1985maximal} provides 
output-sensitive algorithms for the same problem, 
achieving a running time of $O(N\log(h+1))$ for dimensions $d=2,3$ 
and $O(N(\log(h+1))^{d-2})$ for fixed dimensions 
$d\geq 4$, where $h$ denotes the number of maximal vectors,
thereby demonstrating that the computational 
complexity can be reduced when the number of maximal elements is small.
Their query model differs from ours in that comparisons between individual 
components of the vectors are permitted,
rather than applying the order relation to whole vectors directly.
This makes their comparison oracle more powerful, 
since a comparison of whole vectors 
can be simulated by at most $d$ comparisons between individual vector components, 
whereas the converse is not true in general.

From the perspective of quantum computation, 
a foundational result closely related to the problem considered in this work 
is the algorithm introduced in \cite{durr1996minimum}, 
which finds the minimum of a totally ordered set of
$N$ elements using $O(\sqrt{N})$ quantum queries. 
This raises the natural question of to what extent the computational advantages 
carry over to partially ordered sets, 
where multiple mutually incomparable minimal elements may exist.

The underlying idea of iteratively applying Grover
search to obtain successively better solutions
was subsequently studied under the name
Grover adaptive search in \cite{BBW03,BBW05}.
A generalization to multiobjective optimization
was proposed and experimentally investigated
in \cite{FBV17}.
While the theoretical analyses in the single-objective
setting exploit the total ordering, 
the corresponding query complexity
bound for arbitrary partially ordered sets
is not established in these works.
We provide such an analysis, showing that
a minimal element can be reached from any
starting point using $O(\sqrt{N})$ queries
to the partial order with bounded error probability.

The problem of searching 
for a particular element in a partially ordered set has been 
studied in \cite{Mon09}, 
where two different search models are considered and it is shown that, 
in both models, the achievable quantum speedup in query complexity is at most quadratic, 
up to logarithmic factors. 
However, the problem considered there is that of locating a target element 
by exploiting the structure of a given partial order, 
rather than identifying the set of all minimal elements.

The authors in \cite{ABNH14,ABBNH15}
developed quantum algorithms for Pareto-optimal routing,
based on the classical approach in \cite{clarkson1994},
which can be generalized to our setting 
of arbitrary posets.
When translating their result into our query model,
this provides an upper bound of $O(h^2\sqrt{N})$
on query complexity.

If $h$ is known in advance, then 
an upper bound of $O(N \sqrt{N-h+1})$
is contained implicitly in the work
\cite{durr2006quantum}.
The dependency on $h$ is eliminated 
in \cite{jklm}
while introducing  a polylogarithmic factor.

More recent work on computational geometry investigates
the problem of
finding the maximal
elements of a finite set of points in the plane with
respect to coordinatewise dominance.
For lexicographically sorted points,
\cite{fukuzawa2025maxima} provides a quantum algorithm
with complexity $\widetilde{O}(\sqrt{Nh})$,
where $h$ denotes the number of maximal elements.
This result was extended to arbitrarily
ordered points in \cite{ER26}.
Both works also establish analogous complexity bounds
for computing planar convex hulls.
The query model considered in these works, however,
assumes oracle access to the coordinates of individual
points.

\subsubsection*{Our contribution}
We show that 
the bounded-error expected quantum query complexity of finding all minimal elements
of a finite poset is $\Theta(h \sqrt{N-h+1})$.

To establish the upper bound, we provide two algorithms, 
one that is advantageous for problem instances with 
large Pareto fronts and one for instances with small Pareto fronts.

The first algorithm is based on the greedy algorithm in \cite{durr2006quantum},
which provides an upper bound of $O(N \sqrt{N-h+1})$, when $h$ is known.
By introducing an alternative approach to managing the query counter, 
our extension removes the original algorithm's dependency on prior knowledge of $h$.

Our second algorithm builds on the work in \cite{clarkson1994}
and \cite{ABNH14,ABBNH15}. 
The latter work provides an upper bound of $O(h^2 \sqrt{N})$,
which we improve in two ways to arrive at $O(h \sqrt{N})$.

First, to identify elements that are not dominated
by the current set of minimal elements,
we apply robust Grover search
(see \Cref{thm:grover_bounded_error}), with standard
Grover search (see \Cref{thm:grover_exact}) serving
as the bounded-error evaluator.

Second, we introduce an alternative strategy for
mitigating the accumulation of errors.
Errors may occur with bounded probability during
both the identification of elements that are not
dominated by the current Pareto front approximation
and the subsequent descent procedure.
The approach proposed by \Cite{ABBNH15} addresses
this issue by performing a self-repair procedure
after each insertion.
However, this approach has two limitations in our
setting.
First, the procedure may require $\Theta(h^2)$
oracle queries, which exceeds our desired upper
bound whenever $h=\omega(\sqrt{N})$.
Second, the use of a bounded-error evaluator
introduces an additional source of error, as a
newly inserted candidate may be dominated by a
previously discovered element.
Such errors may remain uncorrected by the
self-repair procedure.

We overcome both limitations by replacing the
self-repair procedure with a final verification
and cleanup step.
By allowing nonminimal elements to persist in
the Pareto front approximation throughout the
computation, our algorithm can tolerate their
insertion without requiring success probability
amplification at every iteration.
In combination with robust Grover search, this
enables us to achieve an overall expected query
complexity of $O(h\sqrt{N})$ with bounded error
probability.

For the lower bound, we apply Ambainis's adversary
method \cite{ambainis2002quantum}
to the problem of distinguishing between 
two families of posets whose Pareto front sizes differ by one.
This yields a lower bound on the worst-case query 
complexity 
and leaves open which of the two families contains a hard problem instance.
We address both issues simultaneously 
by introducing a truncation argument.

We establish two further results concerning the role of the output size $h$. 
First, by adapting the preceding reduction, 
we show that counting the minimal elements has the same 
output-sensitive expected quantum query complexity as finding the Pareto front.

Second, we investigate whether prior knowledge of $h$ 
facilitates the computation of the Pareto front. 
We introduce a different reduction in 
which both families share the same Pareto front size. 
This allows us to establish that the asymptotic query complexity remains 
unchanged if $h<N$. 
The case $h=N$ is trivial, as the entire set can 
be returned without performing any queries.

A further contribution we want to mention is 
that we extend the analysis of the minimum-finding algorithm
of \cite{durr1996minimum} to arbitrary
finite partially ordered sets.
The analysis in \cite{durr1996minimum} 
relies on the fact that, in a totally ordered set, 
if an element has $s>0$ strict predecessors, 
then a uniformly chosen strict predecessor itself 
has a number of strict predecessors uniformly distributed over 
$\menge{0,\ldots,s-1}$. 
This property fails for arbitrary partial orders.
We show that our descent procedure
reaches a minimal element with bounded error probability
using $O(\sqrt{N})$ queries to the partial order,
regardless of the starting point.

We also show that the classical upper bound of
$O(Nh)$ established by \cite{clarkson1994}
is asymptotically optimal for every output size $h$,
even for randomized algorithms with bounded error
and expected query complexity.
To the best of our knowledge, this output-sensitive
lower bound has not been explicitly established
in the literature.
\section{Basic definitions and tools}
\label{sec:basics}

\subsection*{Problem description}
A \emph{partially ordered set} is a tuple 
$(A, \preceq)$ such that $A$ is an arbitrary set 
and $\preceq$ is a
reflexive, antisymmetric and transitive
binary relation on $A$.
An element $a \in A$ is said to be \emph{minimal}
if it has the following property:
\begin{align*}
    \forall\, b \in A: b \preceq a \implies b = a,
\end{align*}
that is, there are no elements in $A$ that are 
smaller than $a$ with respect to $\preceq$.
The set of all minimal elements in $A$
will be denoted as $\Min{A}$.
In general, a poset has multiple minimal elements.
We are interested in the problem
of finding $\Min{A}$
for a finite set $A$ and an 
arbitrary partial order $\preceq$ on $A$.
The set $\Min{A}$ is also commonly referred to as the \emph{Pareto front}
of $A$.
To avoid uninteresting case distinctions,
we will assume throughout the paper that $A$ has at least two elements.

We now give a more precise description of 
the associated computational problem. 
Given a finite poset $(A, \preceq)$, 
fix an arbitrary indexing of the elements of $A$, 
say $A = \menge{a_1, \ldots, a_N}$.
The partial order $\preceq$ can be identified 
with a matrix $X \in \menge{0,1}^{N \times N}$ by setting 
\begin{align*}
    X_{i,j} := 
    \begin{cases}
        1, & \text{if $a_i \preceq a_j$}, \\
        0, & \text{else}.
    \end{cases}
\end{align*}
Conversely, let $A = \menge{a_1, \ldots, a_N}$ 
be an $N$-element set of some abstract symbols.
Every matrix $X \in \menge{0,1}^{N \times N}$
with the additional properties that, 
for all $i,j,k \in \menge{1,\ldots,N}$,
we have
$X_{i,i} = 1$ (reflexivity), 
$X_{i,j} + X_{j,i} \leq 1$ for $i \neq j$ (antisymmetry)
and 
$X_{i,j} X_{j,k} \leq X_{i,k}$ (transitivity),
gives rise to a unique partial order on $A$
by setting 
\begin{align}
    \label{eq:partial_order_on_symbols}
    a_i \preceq a_j :\iff X_{i,j} = 1.
\end{align}
Thus, for $N \in \N$, the set of 
all partial orders on an $N$-element set
can be encoded as 
\begin{align*}
    \PO[N] :=
    \left\{
        X \in \menge{0,1}^{N \times N}
        \,\middle|\,
        \begin{aligned}
            &\forall\, i,j,k \in \menge{1,\ldots,N}:
            X_{i,i} = 1,
            X_{i,j} + X_{j,i} \leq 1\\
            &\text{if $i \neq j$ and $X_{i,j} X_{j,k} \leq X_{i,k}$}
        \end{aligned}
    \right\}.
\end{align*}
Given a matrix $X \in \PO[N]$,
we will write $\Min{X}$ for the set of all minimal elements in the poset 
$(A, \preceq)$, where $A = \menge{a_1, \ldots, a_N}$ 
is a set of abstract symbols and $\preceq$ is given by 
\cref{eq:partial_order_on_symbols}.

The set of minimal elements in a poset $(A, \preceq)$ can be identified with 
its indicator bitstring in $\menge{0,1}^N$, whose 
$i$-th entry is equal to $1$ if and only if $a_i$ is minimal.
Thus, the goal of this paper is to study the quantum query complexity of calculating, 
for every $N \in \N$, 
the vector-valued Boolean function 
\begin{align*}
    f_{N}: \PO[N] \longrightarrow \menge{0,1}^N, \quad X \longmapsto \ind{\Min{X}},
\end{align*}
where $\ind{\Min{X}}$ denotes
the indicator bitstring of $\Min{X}$.

Our primary interest lies in output-sensitive complexity,
that is,
we will investigate how the complexity of computing $\Min{X}$ 
depends on $N$, as well as on the cardinality $\#\Min{X}$.
We therefore sometimes distinguish between
problem instances with different numbers of minimal elements and write,
for $N \in \N$ and $1 \leq h \leq N$, 
\begin{align*}
    \PO[N][h] := \Menge{X \in \PO[N]}{\#\Min{X} = h}.
\end{align*}

\subsection*{Model of computation}
We study the complexity of computing $f_N$ in the quantum query model.
Intuitively, we want to determine the number of pairwise comparisons 
needed to identify all minimal elements of a poset.

Formally, we adopt the query model described in \cite{AmbainisDeWolf2001}.
When computing $f_N$, an algorithm can access the input 
$X \in \PO[N]$ only through oracle queries.
This oracle returns the entry $X_{i,j}$  
when queried on $(i,j)$.
As a unitary $O$, it acts as 
\begin{align*}
    \ket{i,j,b} \longmapsto \ket{i,j,b \oplus X_{i,j}},
\end{align*}
with $b \in \menge{0,1}$ and 
possible ancilla qubits omitted from the notation.
In this model, a quantum algorithm is given as a 
sequence of unitaries $U_0, \ldots, U_T$ interleaved with calls to the oracle $O$,
\begin{align}
    \label{eq:list_of_unitaries}
    U_T O U_{T-1} O \cdots U_1 O U_0,
\end{align}
together with a dedicated flag-qubit, 
which is measured after each $U_i$.
The measurement result on this flag-qubit indicates
whether the computation halts or continues.
It is introduced to allow for a random number of oracle queries 
during the execution of the algorithm.
The $U_i$ are independent of the input $X$. 
Both $T$ and the $U_i$ depend on $N$. 

The computation begins in the state $\ket{0}$. 
The unitaries in \cref{eq:list_of_unitaries} are applied in sequence, 
with the flag-qubit being measured after each $U_i$. 
The algorithm halts either when the flag-qubit signals 
termination or when the end of the sequence in \cref{eq:list_of_unitaries} 
is reached. 
Upon termination, the current quantum state is measured, 
and the classical content of a designated output register 
is taken as the output of the algorithm.

For readability, we often use pseudocode 
to describe algorithms in subsequent sections.
Every algorithm provided in pseudocode can be translated 
into an algorithm from our query model above,
with all statements concerning query counts remaining valid.

Let $\A$ be a quantum algorithm for $N \in \N$ as described above.
The output of $\A$ is a random variable and we are mainly interested 
in algorithms with bounded error,
\begin{align*}
    \Prob{\A(X) = f_N(X)} \geq \frac{2}{3}, \quad \text{for all $X \in \PO[N]$}.
\end{align*}
We write $\Alg{N}$ for the set of all quantum query algorithms 
that calculate $f_N$ with bounded error.

Also, the number of oracle queries during the execution of $\A$ is a random variable 
and we write $T_{\A}(X)$ for the expected number,
and $\tilde{T}_{\A}(X)$ for the maximum (over the algorithm's randomness) number,
of oracle queries
during its execution on input $X \in \PO[N]$.

Finally, for $N \in \N$ and $1 \leq h \leq N$, we define the 
\emph{output-sensitive expected query complexity} for calculating $f_N$ as 
\begin{align*}
    Q(N,h) := \inf_{\A \in \Alg{N}} \max_{X \in \PO[N][h]} T_{\A}(X).
\end{align*}
Although discussed here in the context of computing $f_N$, 
the notions defined in this section apply equally well
to the computation of any Boolean function $f$ in the quantum query model.

\subsection*{Grover search}
The main tool for deriving upper bounds on $Q(N,h)$
will be Grover search.
Since many variants of this algorithm appear in the literature,
we want to specify precisely which properties of the algorithm we rely on.
We will use two variations, one where Grover search uses 
an exact oracle
and one where it uses a bounded-error oracle 
for the evaluation of a Boolean function.

We start with the version using an exact oracle.
To indicate that an algorithm has terminated without finding a 
suitable bitstring, we will use the output $\none$
(which is defined to be an abstract symbol).

\begin{theorem}[Grover search for exact evaluators]
    \label[theorem]{thm:grover_exact}
    Let $n \in \N$ and $D \subseteq \menge{0,1}^n$. 
    Let $g: D \longrightarrow \menge{0,1}$ be a Boolean function
    and $t:= \# g^{-1}(1)$.
    Let $O_g$ be an exact evaluator for $g$, that is, a unitary 
    acting as $O_g\ket{x,b} = \ket{x,b \oplus g(x)}$ using ancillas.
    Let $0 < \delta \leq \tfrac{1}{2}$.
    There is a quantum algorithm $\GS(g,\delta)$
    with the following
    properties:
    \begin{enumerate}[label=(\alph*)]
        \item 
            The algorithm always outputs an element of $g^{-1}(1)$ or $\none$.
        \item 
            If $t > 0$ then, on input $g$ and $\delta$, it outputs
            an $x \in g^{-1}(1)$, 
            chosen uniformly at random,
            with probability at least $1-\delta$.
            During its execution, the expected number of queries to $O_g$
            is at most $O(\sqrt{\#D/t})$ and 
            the maximum number of queries to $O_g$ is at most
            $O(\sqrt{\#D} \log \delta^{-1})$.
        \item 
            If $t = 0$ then, on input $g$ and $\delta$, 
            it outputs $\none$ with certainty, with the same upper bound
            on the maximal number of queries to $O_g$ as above.
    \end{enumerate}
\end{theorem}
The existence of such an algorithm follows from \cite{boyer1998tight}, section 4.
It suffices to equip the algorithm given there with a query counter
that terminates the execution when a suitable query bound is exceeded, 
amplify its success probability by repeated execution, 
and apply Markov's inequality.
Even though the sketched construction uses classical randomized computation
and intermediate quantum measurement,
it still 
can be thought of as an algorithm
in the sense of our quantum query model.
This follows by reversibly simulating classical computation
and applying the principle of deferred measurement.

Let $g$ be a Boolean function as in the theorem above.
A \emph{bounded-error evaluator} for $g$ is a unitary $B_g$
acting as 
\begin{align*}
    B_g \ket{x}\ket{0}_a\ket{0} 
    = \ket{x}
    \left(
        \sqrt{p_x}\ket{\phi_{x,1}}_a\ket{1}
        + \sqrt{1- p_x}\ket{\phi_{x,0}}_a\ket{0}
    \right),
\end{align*}
where $p_x \geq \tfrac{9}{10}$ if $g(x)=1$ and $p_x \leq \tfrac{1}{10}$
if $g(x) = 0$. 
The index $a$ indicates an ancilla register.

\begin{theorem}[Grover search for bounded-error evaluators]
    \label[theorem]{thm:grover_bounded_error}
    Let $n \in \N$ and $D \subseteq \menge{0,1}^n$. 
    Let $g: D \longrightarrow \menge{0,1}$ be a Boolean function
    and $t:= \# g^{-1}(1)$.
    Let $B_g$ be a bounded-error evaluator for $g$.
    There is a quantum algorithm $\RGS[B_g]$
    that outputs an element from $D$ or $\none$,
    with the 
    following properties:
    \begin{enumerate}[label=(\alph*)]
        \item 
            If $t > 0$ then, on input $g$, it outputs
            an $x \in g^{-1}(1)$
            with probability at least $\tfrac{2}{3}$.
            During its execution, the expected number of queries to $B_g$
            is $O(\sqrt{\#D/t})$ and 
            the maximum number of queries to $B_g$ is
            $O(\sqrt{\#D})$.
        \item 
            If $t = 0$ then, on input $g$, 
            it outputs $\none$ with probability at least $\tfrac{2}{3}$, 
            with the same upper bound
            on the maximal number of queries to $B_g$.
    \end{enumerate}
\end{theorem}
The above algorithm is robust against imperfections
in the ability to evaluate $g$, in the sense that it is able 
to output a satisfying assignment for $g$ with basically the same efficiency
guarantees 
as $\GS$.
\Cref{thm:grover_bounded_error} follows from the quantum search
algorithm for bounded-error inputs introduced in
\cite{HoyerMoscaWolf2003}, 
see also \cite{WY24}, Theorem 3.1.

In our application of $\RGS$, 
the role of the bounded-error evaluator 
will be played by $\GS$. 
Note that, for this purpose, 
we only use the unitary part of $\GS$, 
which is obtained by the steps mentioned above 
and 
omitting the final measurement.

\subsection*{Ambainis's adversary method}
Our main tool for deriving lower bounds on $Q(N,h)$
will be Ambainis's adversary theorem 
\cite{ambainis2002quantum}, Theorem 6.1.
It provides a recipe for constructing
decision problems that are hard to solve
for algorithms in the quantum query model.

\begin{theorem}
    \label[theorem]{thm:adversary}
    There is a constant $c > 0$ with the following property.
    Let $n \in \N$ be positive
    and let $Y,Z \subseteq \menge{0,1}^n$.
    Let $f: Y \cup Z \longrightarrow \menge{0,1}$
    with $f(y) \neq f(z)$ if $y \in Y$ and $z \in Z$.
    Let $R \subseteq Y \times Z$ be a relation.
    For each $i \in \menge{1,\ldots,n}$, define 
    $l_{y,i} := \#\Menge{z \in Z}{(y,z) \in R, y_i \neq z_i}$
    for every $y \in Y$, and
    $l_{z,i} := \#\Menge{y \in Y}{(y,z) \in R, y_i \neq z_i}$
    for every $z \in Z$.
    Let $\alpha,\alpha', \beta >0$ 
    have the properties,
    \begin{enumerate}[label=(\arabic*)]
        \item
            for every $y \in Y$, 
            there exist at least $\alpha$ different 
            $z \in Z$ such that $(y,z) \in R$,
        \item
            for every $z \in Z$, 
            there exist at least $\alpha'$ different 
            $y \in Y$ such that $(y,z) \in R$,
        \item 
            for every $(y,z) \in R$ and every 
            $i \in \menge{1,\ldots,n}$ with 
            $y_i \neq z_i$, we have 
            $l_{y,i} l_{z,i} \leq \beta$.
    \end{enumerate}
    Then every quantum query algorithm $\A$ that computes
    $f$ with bounded error
    satisfies
    \begin{align*}
       \max_{X \in Y \cup Z}\tilde{T}_{\A}(X) 
       \geq c \sqrt{\frac{\alpha \alpha'}{\beta}}.
    \end{align*}
\end{theorem}
Note that the model of computation in \cite{ambainis2002quantum}, 
for which the above theorem was formulated originally,
does not utilize flag-qubits that allow for early termination,
so the number of queries an algorithm uses does
not depend on the input.
To simulate an algorithm from our model 
in the model from \cite{ambainis2002quantum},
we can defer measurements until the end
and pad terminated computational branches 
with identity operations and trivial oracle applications,
until every computational branch contains the same number of queries.
This number has to
be the maximal number 
of queries performed by the original algorithm,
hence the $\max$ in the above formulation 
of the adversary theorem.
\section{Statements of the results}
\label{sec:results}

In this section, we are presenting the main results of this paper.
Proofs and constructions of algorithms will be given in the subsequent sections.

We will discuss two algorithms for finding $\Min{X}$, 
one that is advantageous for problem instances with 
large Pareto fronts and one for instances with small Pareto fronts.
We then combine these into a single algorithm.
Recall that, for $X \in \PO[N][h]$,
the quantity $N$ denotes the number of elements in the poset and 
$h$ the size of the Pareto front.

\begin{theorem}
    There is a quantum algorithm 
    that finds the Pareto front of a poset
    with bounded error and uses 
    $O(N \sqrt{N-h+1})$ queries to
    the partial order. 
    More precisely, there is an 
    $\A \in \Alg{N}$
    with 
    \begin{align*}
        \max_{X \in \PO[N][h]} \tilde{T}_{\A}(X) \in O(N \sqrt{N-h+1}).
    \end{align*}
\end{theorem}

\begin{proof}
    Follows from \Cref{thm:witness_search_analysis}.
\end{proof}
The additive constant under the square root accounts for the case $h=N$. 
While the preceding algorithm is designed 
for instances with many minimal elements, 
the following algorithm is particularly well suited 
to instances with a small Pareto front.

\begin{theorem}
    There is a quantum algorithm 
    that finds the Pareto front of a poset
    with bounded error and uses 
    $O(h \sqrt{N})$ queries to
    the partial order in expectation. 
    More precisely, there is an 
    $\A \in \Alg{N}$
    with 
    \begin{align*}
        \max_{X \in \PO[N][h]} T_{\A}(X) \in O(h \sqrt{N}).
    \end{align*}
\end{theorem}

\begin{proof}
    Follows from \Cref{thm:final}.
\end{proof}

Somewhat interestingly, 
a comparison of the two query bounds shows
a connection to the golden ratio.
Let $h^{*} := N/2 (\sqrt{5 + 4/N} - 1)$. 
We have
\begin{align*}
    \min \menge{N \sqrt{N-h+1}, h \sqrt{N}}
    =
    \begin{cases}
        h \sqrt{N}, &\text{for $h \leq h^{*}$}, \\
        N \sqrt{N-h+1}, &\text{for $h > h^{*}$},
    \end{cases}
\end{align*}
for all $N \in \N$ and $1 \leq h \leq N$, where 
$h^{*}$ is related to the golden ratio $\varphi = (1+\sqrt{5})/2$
by $\lim_{N \to \infty} \tfrac{h^{*}}{N} = \tfrac{1}{\varphi}$.

We can construct a single algorithm by interleaving 
the two algorithms above, 
alternating between them after each oracle query and 
returning the output of whichever algorithm terminates first. 
Up to an additive constant, 
the combined algorithm performs at most twice the number of queries of the faster 
execution, 
and its error probability is bounded by the sum of the individual error probabilities.
Further, the golden ratio gives the following estimate on the combined
query bound,
\begin{align*}
    h\sqrt{N-h+1}
    \leq \min \menge{ h\sqrt N, N\sqrt{N-h+1}}
    \leq\varphi \cdot h\sqrt{N-h+1}.
\end{align*}
Consequently,
we arrive at the following result.
\begin{corollary}
    \label[corollary]{cor:tight_bound_on_finding}
    The output-sensitive expected quantum query complexity
    for finding the Pareto front in a poset satisfies
    $Q(N,h) \in O(h \sqrt{N-h+1})$.
\end{corollary}
By using the adversary method, we also show that this bound is sharp.

\begin{theorem}
    \label[theorem]{thm:lower_bound}
    The output-sensitive expected quantum query complexity
    for finding the Pareto front in a poset satisfies
    $Q(N,h) \in \Omega(h \sqrt{N-h+1})$.
\end{theorem}

\begin{proof}
    See \Cref{sec:lower_bounds}.
\end{proof}

The proof technique used to show \Cref{thm:lower_bound}
actually implies that the stated lower bound 
also holds for the problem of counting
minimal elements in a poset.
Together with the upper bound in \Cref{cor:tight_bound_on_finding},
we arrive at the same tight bound for the counting version of the problem.

\begin{theorem}
    \label[theorem]{thm:theta_bound_counting}
    The output-sensitive expected quantum query complexity
    for counting the points on the Pareto front of a poset is
    $\Theta(h \sqrt{N-h+1})$.
\end{theorem}

\begin{proof}
    See \Cref{sec:lower_bounds}.
\end{proof}

Finally, we show that the problem of calculating the Pareto front 
cannot be simplified by supplying the size of the unknown Pareto front 
as additional information. 
Again, this is shown by applying the adversary method,
but using a different reduction. 
Note that, 
if an algorithm knows $h = N$ in advance,
then it can output the entire set without making any queries.
\begin{theorem}
    \label[theorem]{thm:tight_bound_known_h}
    The output-sensitive expected quantum query complexity
    for finding the Pareto front in a poset if $h$ is 
    known in advance is
    $\Theta(h \sqrt{N-h+1})$ in the case $h < N$,
    and zero otherwise.
\end{theorem}

\begin{proof}
    See \Cref{sec:lower_bounds}.
\end{proof}
\section{Algorithm for large Pareto fronts}
\label{sec:large_front}

We start with the algorithm that is advantageous to large Pareto fronts,
as it will be used as a subroutine in the algorithm for 
small Pareto fronts.

The algorithm we present here is based on 
a greedy algorithm first introduced in 
\cite{durr2006quantum}.
Our extension addresses a limitation of the original algorithm 
by introducing a different way of managing the query counter,
thereby removing the necessity of knowing the size of
the Pareto front beforehand.

The original algorithm provides a unified approach to a wide range of 
optimization problems. 
In particular, 
the problem of finding all minimal elements of a poset
can be reduced to the problem considered in \cite{durr2006quantum}.
While its precise formulation lies beyond the scope of this paper,
we wish to emphasize that the application of the original algorithm
to our setting already implies an upper bound of 
$O(N \sqrt{N-h+1})$. 
This result, 
however, 
relies on the stronger assumption that the value of $h$ 
is provided to the algorithm in advance (Remark 1 in \cite{durr2006quantum}).
We circumvent this problem by introducing a different stopping rule 
based on the query count.

We also note that a similar approach 
presented in \cite{jklm} dispenses with the assumption that $h$ 
is known in advance. 
This approach, however, introduces 
an additional polylogarithmic factor that our algorithm avoids.

The idea behind both approaches is simple. 
Instead of searching for minimal elements, 
we search for nonminimal ones, 
since nonminimality admits a natural certificate 
that can be found using Grover search.

Let $(A, \preceq)$ be a poset.
We want to apply Grover search to the search space $A \times A$
and look for tuples $(y,x) \in A \times A$ with $y \preceq x$ and $y \neq x$.
Thus $y$ certifies that $x$ is not minimal. 
We include $x$ in a set of known nonminimal elements and instruct
subsequent applications of Grover search to avoid finding tuples where 
the second component is already known to be nonminimal. 

For $D \subseteq A$, define the Boolean function 
\begin{align*}
    f_D: A \times A &\longrightarrow \menge{0,1}, \\
    (y,x) &\longmapsto 
    \begin{cases}
        1, &\text{if $y \preceq x$ and $y \neq x$ and $x \notin D$}, \\
        0, &\text{else}.
    \end{cases}
\end{align*}
The function $f_D$ can be evaluated with one query to the 
partial order.

\begin{algo}
    \label[algo]{alg:witness_search}
    Given a poset $(A, \preceq)$.
    \begin{enumerate}[label=(\arabic*)]
        \item 
            $D \gets \emptyset, N \gets \#A$ and initialize query counter 
            $q \gets 0$.
            Let $K>0$ 
            be a sufficiently large constant, to be specified in the analysis below.
        \item 
            $j \gets \#D, \varepsilon_j \gets \frac{1}{K(j+1)^{2}},
                B_j \gets \lceil KN\sqrt{j+1} \rceil$.
        \item 
            Run $\GS[f_D][\varepsilon_j]$ while 
            simultaneously doing the following:
            before an oracle call is performed, check if $q = B_j$.
            If true, return $A \setminus D$, else, 
            perform the oracle call and set $q \gets q+1$.
        \item 
            If $\GS[f_D][\varepsilon_j]$ returns $\none$, return $A \setminus D$.
            If $\GS[f_D][\varepsilon_j]$ returns a pair $(y,x) \in A \times A$, set 
            $D \gets D \cup \menge{x}$ and go to step (2).
    \end{enumerate}
\end{algo}
The intuition behind the accounting strategy for $q$
is that every iteration of the main loop is 
given its own (cumulative) query budget $B_j$ that
has the following two properties.
First, it is large enough that a nonminimal element will be found with
high probability, 
and second,
it leads to a useful upper bound for Markov's inequality
that can be used to bound the error probability without knowing $h$ 
in advance.

\begin{theorem}
    \label{thm:witness_search_analysis}
    \Cref{alg:witness_search} outputs the Pareto front with 
    probability at least $0.99$.
    On every execution, 
    it uses $O(N \sqrt{N - h + 1})$ queries to the partial order.
\end{theorem}

\begin{proof}
    The loop counter $j$ satisfies $j \leq N - h$.
    If $j = N - h$, then 
    every nonminimal element has already been found, 
    and the algorithm returns the correct answer.
    Thus, the largest value the query bound $B_j$ can attain is 
    $O(N \sqrt{N-h+1})$, proving the statement about the number of oracle calls.

    Let $Q_j$ be the random variable counting the number 
    of queries during iteration $j$.
    There are two types of events that can cause the algorithm 
    to output a wrong answer.
    First, it may happen that during iteration $j$, the query budget $B_j$
    is used up before a new nonminimal element has been found.
    The natural random variable to describe this event 
    is
    \begin{align*}
        Z:= \max_{0 \leq j < N-h} \sum_{i=0}^{j}\frac{Q_i}{\sqrt{j+1}}
    \end{align*}
    since the mentioned event is then a subset of $\menge{Z \geq KN}$.
    Second, Grover search may output $\none$ in 
    step (4) before every nonminimal has been found. 

    We will bound the probability of each error type 
    separately. 
    The union bound will then imply the assertion.

    For the first error type,
    note that 
    at every iteration $j$, there are 
    $N-h-j$ nonminimal elements left.
    \Cref{thm:grover_exact} therefore implies 
    $\E(Q_j) \leq c \sqrt{\frac{N^2}{N-h-j}}$ with a constant $c > 0$.
    Consider the weighted random variable 
    \begin{align*}
            W := \sum_{j=0}^{N-h-1} Q_j / (\sqrt{j+1}).
    \end{align*}
    We have $Z \leq W$ and
    \begin{align*}
        \E(W) 
        \leq c N \sum_{j=0}^{N-h-1} \frac{1}{\sqrt{(j+1)(N-h-j)}}
        \leq \frac{2cN}{\sqrt{N-h+1}}\sum_{k=1}^{N-h}\frac{1}{\sqrt{k}}
        \leq 4cN.
    \end{align*}
    Here, we have used $\sqrt{N-h+1} \leq \sqrt{j+1} + \sqrt{N-h-j}$
    and $\sum_{k=1}^{N-h} k^{-1/2} \leq 2 \sqrt{N-h}$.
    Markov's inequality implies the following estimate 
    on the probability that the first error type occurs,
    \begin{align*}
        \Prob{Z \geq KN} \leq \Prob{W \geq KN} \leq \frac{4c}{K}.
    \end{align*}

    By \Cref{thm:grover_exact} and the union bound, 
    the probability of the second error type is at most
    \begin{align*}
        \sum_{j=0}^{N-h-1}\varepsilon_j
        \leq \frac{1}{K}\sum_{j=1}^{\infty}\frac{1}{j^2}
        \in O(1/K).
    \end{align*}
    Since the probability of either error type is $O(1/K)$, 
    choosing $K$ sufficiently large ensures that the overall 
    error probability is at most $0.01$.
\end{proof}

\begin{remark}
    Although our main goal is to establish a 
    tight bound on the expected query complexity,
    we note, however, that the bound in the 
    preceding theorem holds even 
    in the worst case (over the algorithm's randomness)
    and thus also in expectation.
    The worst-case statement will be used in the proof 
    of \Cref{thm:final}.
\end{remark}
\section{Algorithm for small Pareto fronts}
\label{sec:small_front}

Our algorithm with $O(h \sqrt{N})$
expected query complexity builds upon a specific
search strategy that was introduced 
in \cite{clarkson1994} for classical computation.
The basic idea 
is to maintain a 
set that serves as a Pareto front approximation
and identify elements that are not dominated by it
(i.e. elements that are smaller or not comparable to the elements 
in the approximation).
These identified elements then serve as a starting point 
for a descent procedure,
which eventually halts at a minimal element.

A closely related strategy in the context 
of quantum computing was developed 
in \cite{ABNH14,ABBNH15} for Pareto-optimal routing. 
They measure complexity in what the authors called ``sequential complexity'' and ``parallel complexity'',
with sequential complexity being 
closest to our query complexity
defined in \Cref{sec:basics}.
With respect to sequential complexity,
they show an upper bound of $O(h^2 \sqrt{N})$.
We refine their method in two ways
to arrive at the bound of $O(h \sqrt{N})$
in the query complexity model.
    
First, we use
the robust version of Grover search (see \Cref{thm:grover_bounded_error}),
with the bounded-error evaluator being 
the usual version of Grover search (see \Cref{thm:grover_exact}),
to 
identify elements that are not dominated by the current 
Pareto front approximation.

Second, we address the accumulation of errors  
more efficiently.
The process of identifying elements that are not dominated 
by the current Pareto front approximation,
as well as the subsequent descent procedure,
is allowed to be erroneous with bounded probability.
\Cite{ABBNH15} employ a self-repair procedure after
each insertion
that may require
$\Theta(h^2)$ oracle queries, 
exceeding our desired upper bound whenever $h=\omega(\sqrt{N})$.
We therefore replace their error mitigation technique 
with a verification 
and cleanup procedure at the end,
which allows nonminimal elements to remain 
in the Pareto front approximation.
Together with the use of robust Grover search,
this allows us to establish an overall expected
query complexity of $O(h\sqrt{N})$
with bounded error probability.

We start by collecting the various subroutines needed
for the algorithm.
Let $(A, \preceq)$ be a finite poset 
and set $N:= \#A$ and $h:=\#\Min{A}$ 
throughout this section.

\subsection*{Subroutine for finding elements that are not dominated by a set $S$}
Let $S \subseteq A$ be a subset.
To every element $x \in A$, we can associate the Boolean function 
\begin{align*}
    g_x : S \longrightarrow \menge{0,1}, 
    \quad
    s \longmapsto 
    \begin{cases}
        1, &\text{if $s \preceq x$}, \\
        0, &\text{else},
    \end{cases} 
\end{align*}
and to $S$, we can associate the Boolean function 
\begin{align*}
    g_S: A \longrightarrow \menge{0,1},
    \quad
    x \longmapsto 
    \begin{cases}
        1, &\text{if $g_x(s) = 0$ for every $s \in S$,} \\
        0, &\text{else}.
    \end{cases}
\end{align*}
Thus, $x \in A$ is not dominated by $S$ if and only if $g_S(x) = 1$.
We write $R(S) := \Menge{x \in A}{g_S(x) = 1}$ for the set of all elements
that are not dominated by $S$.
The next lemma shows how robust Grover search can be used to
efficiently find elements in $R(S)$.
\begin{lemma}
    \label[lemma]{lem:residual_search}
    There is an algorithm that, on input $S$, returns an $x \in R(S)$
    with probability at least $\tfrac{2}{3}$ if $R(S) \neq \emptyset$,
    and returns $\none$ with probability at least $\tfrac{2}{3}$ 
    if $R(S) = \emptyset$.
    Its maximum (over the algorithm's randomness) 
    number of queries to the partial order 
    is $O(\sqrt{N (\#S + 1)})$,
    and,
    if $R(S) \neq \emptyset$,
    its expected number of queries to the partial order is 
    $O(\sqrt{\frac{N (\#S + 1)}{\# R(S)}})$.
\end{lemma}

\begin{proof}
    If $S = \emptyset$ return an arbitrary element in $A$.
    Otherwise, we can consider the following quantum algorithm
    for calculating $g_S$:
    run $\GS[g_x][1/10]$ and set the output to $1$ if Grover search 
    returned $\none$, and to $0$ otherwise. 
    By \Cref{thm:grover_exact}, this algorithm calculates 
    $g_S$ with error probability at most $1/10$ and uses 
    $O(\sqrt{\#S})$ oracle queries.

    Turn this algorithm into a bounded-error evaluator for $g_S$
    and run robust Grover search.
    The assertions regarding the probability of error and the 
    query complexity then follow from 
    \Cref{thm:grover_bounded_error}.
\end{proof}

The algorithm constructed above 
will be denoted as $\FNDB$.

\subsection*{Subroutine for descending into a minimal element}
The idea of iteratively applying Grover search to find 
a minimal element has been introduced 
for the special case of total orders 
in \cite{durr1996minimum},
where an upper bound of $O(\sqrt{N})$ 
in expectation was derived.
This technique also yields an upper bound 
of $O(\sqrt{N})$ for arbitrary posets.
However, the original analysis in \cite{durr1996minimum} 
relies on the existence of a total order and does not
immediately extend to arbitrary partial orders.
We provide a rigorous analysis of a variant of
this procedure for arbitrary finite partially
ordered sets.

For $y\in A$, let $L(y)=\Menge{x \in A}{\text{$x \preceq y$ and $x \neq y$}}$ 
and let $\ind{L(y)}$ be the indicator function of $L(y)$.
It can be calculated using one query to the partial order.
The following algorithm generalizes \cite{durr1996minimum}.

\begin{algo}[$\DA$]
\label[algorithm]{alg:descent-amplified}
    Given a poset $(A, \preceq)$, $z\in A$ and $0<\delta\leq 1/2$.
    \begin{enumerate}[label=(\arabic*)]
        \item 
            Set $R\gets\left\lceil\log_2(1/\delta)\right\rceil$
            and 
            $B\gets\left\lceil2K\sqrt N\right\rceil$,
            where $K>0$ is a sufficiently large constant
            to be specified in the proof of \Cref{lem:descent_infinite},
            see \cref{eq:paramter_K_in_descent}.
        \item 
            Perform the following for $R$ rounds in total.
            \begin{enumerate}[label=(\alph*)]
                \item
                    Initialize query counter $q \gets 0$.
                \item 
                    Run $\GS[\ind{L(z)}][1/2]$ while 
                    simultaneously keeping the query counter updated.
                \item 
                    If the search returns $x\in A$, set $z\gets x$.
                    If it returns $\none$, leave $z$ unchanged.
                    In either case return to step (b).
                \item 
                    End the current round just before query 
                    $B+1$ would be made, discarding
                    any unfinished search.
            \end{enumerate}
        \item 
            Return the current $z$.
    \end{enumerate}
\end{algo}
To choose the query budget $B$, we show how the upper bound in 
\cite{durr1996minimum} 
can be generalized to arbitrary, not necessarily total, posets.
The reason why the result for total orders does not translate 
immediately to arbitrary partial orders is the following:
in a totally ordered set, choosing $x$ uniformly at random from $L(z)$ 
makes $\#L(x)$ uniformly distributed over $\menge{0,\ldots,\#L(z)-1}$. 
For arbitrary partial orders, this is no longer true. 
\begin{lemma}
    \label[lemma]{lem:descent_infinite}
    Let $z \in A$ and consider the following infinite process.
    \begin{enumerate}[label=(\arabic*)]
        \item 
            Run $\GS[\ind{L(z)}][1/2]$.
        \item 
            If the search returns $x\in A$, set $z\gets x$.
            If it returns $\none$, leave $z$ unchanged.
            In either case return to step (1).
    \end{enumerate}
    Let $T_z$ 
    denote the random variable  
    counting the number of queries until $z$ first becomes minimal.
    Then there is a constant $K > 0$ such that 
    $\E(T_z) < K\sqrt{N}$.
\end{lemma}

\begin{proof}
Let $z \in A$.
We group the possible positive values of $\#L(z)$
into intervals of the form $[2^k,2^{k+1})$,
where $k \in \mathbb{N}_0$.
We first show that, 
if $2^k \leq \#L(z) < 2^{k+1}$, 
the process described in the lemma leaves the current interval
with probability greater than $1/2$,
while using at most 
$2c_G \sqrt{N/\#L(z)}$ queries in expectation,
where $c_G > 0$ is a constant.

Let $s:= \#L(z) > 0$
and choose $b$ with $2^b\leq s<2^{b+1}$. 
Consider the random variable $H_z$ 
counting the number of queries up to (and including) 
the first time $\GS[\ind{L(z)}][1/2]$ returns not $\none$, 
and let $z_1$ be its output.
According to \Cref{thm:grover_exact}, 
each call to $\GS$ returns not $\none$ with probability at 
least $1/2$ and uses at most $c_G \sqrt{N/s}$ 
queries in expectation, for a constant $c_G > 0$.
Since each unsuccessful call leaves $z$ unchanged
and successive calls are independent,
the number of calls up to and including 
the first successful one follows a geometric distribution with 
success probability greater than or equal to $1/2$. 
Therefore
\begin{align}
    \label{eq:bound_on_E(H)}
    \E(H_z) \leq 2c_G \sqrt{\frac{N}{\#L(z)}} \leq 2c_G \sqrt{\frac{N}{2^b}}.
\end{align}
It remains to show that $z_1$ has left the current interval
with probability greater than $1/2$. 
Let $s_1 := \#L(z_1)$. 
We have 
\begin{align*}
    \Prob{s_1 < 2^b} 
    = \frac{\#{\Menge{u \in L(z)}{\#{L(u)} < 2^b}}}{\#{L(z)}},
\end{align*}
because Grover search draws $z_1$ uniformly at random 
from $L(z)$ according to \Cref{thm:grover_exact}.
To estimate the numerator,
we will consider a linear extension 
of the poset $(L(z), \preceq)$.
Write $L(z) = \menge{u_0, u_1, \ldots, u_{s-1}}$
in the following way:
set $u_0 \in \Min{L(z)}$ and set 
$u_i \in \Min{L(z) \setminus \menge{u_0,\ldots,u_{i-1}}}$
for $0 < i \leq s-1$.
The linear extension of $\preceq$ on $L(z)$ is then given by 
\begin{align*}
    u_i \preceq^{*} u_j :\iff i \leq j,
\end{align*}
where $\leq$ is the order relation on integers.
Because $\preceq^{*}$ extends $\preceq$, we have 
$u_i \preceq u_j \implies u_i \preceq^{*} u_j$.
Therefore $L(u_i) \subseteq \menge{u_0, \ldots,u_{i-1}}$
and thus $\#{L(u_i)} \leq i$.
So $u_0, u_1, \ldots, u_{2^b-1} \in \Menge{u \in L(z)}{\#{L(u)} < 2^b}$
and therefore 
\begin{align}
    \label{eq:bound_on_prob}
    \Prob{s_1 < 2^b} 
    = \frac{\#{\Menge{u \in L(z)}{\#{L(u)} < 2^b}}}{\#{L(z)}}
    \geq \frac{2^b}{s} > \frac{1}{2}.
\end{align}
This shows the assertion from the beginning of the proof.

Now, we associate to each interval $[2^k,2^{k+1})$
the quantity
\begin{align*}
    w_k: =4 c_G\sqrt{N/2^k}.
\end{align*}
Further, for $m \in \N_0$, define 
\begin{align*}
    V(m):=\sum_{\substack{k\geq 0\\2^k\leq m}} w_k,
\end{align*}
which, intuitively, is an upper bound 
for the expected query count of
traversing all intervals that may be visited
when $\#L(z)=m$.
We will now prove 
\begin{align*}
    \E(T_z) \leq V(\#L(z))
\end{align*}
by induction on $\#L(z)$.
This implies the assertion of the lemma,
since 
\begin{align*}
    V(\#L(z)) < 4c_G \sqrt{N} \sum_{k=0}^{\infty}2^{-k/2} 
    = \left(\frac{4c_G}{1-2^{-1/2}}\right) \sqrt{N}.
\end{align*}
This also shows that the parameter $K$ in 
\Cref{alg:descent-amplified}
can be chosen as 
\begin{align}
    \label{eq:paramter_K_in_descent}
    K = \frac{4c_G}{1-2^{-1/2}}.
\end{align} 
The base case $s=0$ follows from $V(0)=0$.
For $s > 0$, we have $s_1 < s$ 
since $L(z_1) \subseteq L(z)\setminus \menge{z_1}$. 
Moreover, if $s_1 < 2^b$, 
then the term $w_b$ no
longer occurs in $V(s_1)$. 
Hence
$V(s_1) \leq V(s) -  w_b \ind{\menge{s_1<2^b}}$.
Conditional on $z_1$, 
the expected number of remaining queries is at most $V(s_1)$ by the 
induction hypothesis (note that $s_1 < s$ as shown above).
Combining \cref{eq:bound_on_E(H)} and \cref{eq:bound_on_prob}, 
we obtain
\begin{align*}
    \E(T_z) \leq \E(H_z) + \E(V(s_1)) \leq \frac{w_b}{2} + V(s) - w_b \Prob{s_1 < 2^b}
    \leq V(s),
\end{align*}
which concludes the induction.
\end{proof}

\begin{lemma}
    \label[lemma]{lem:descent-amplified}
    For every $z\in A$ and $0<\delta\leq 1/2$,
    we have $\D[z][\delta] \preceq z$
    and $\Prob{\D[z][\delta] \in \Min{A}}\geq 1-\delta$.
    On every execution $\DA$ uses 
    $O(\sqrt N\log(1/\delta))$
    queries to the partial order.
\end{lemma}

\begin{proof}
    A single round in \Cref{alg:descent-amplified} 
    ends at a nonminimal element 
    if and only if no minimal element was reached 
    before the algorithm attempts query number $B+1$.
    Markov's inequality combined with \Cref{lem:descent_infinite} implies 
    that the probability of a round ending in a nonminimal element 
    is at most 
    $\frac{K\sqrt{N}}{\lceil 2K\sqrt{N}\rceil}\leq \frac{1}{2}$.
    Since a nonminimal final output requires all $R$ rounds to end at
    nonminimal elements, the error probability is
    at most $2^{-R}\leq\delta$.

    Finally, each of the $R$ rounds uses at most $B$ queries,
    so the total number of queries is at most $BR \in O(\sqrt N\log(1/\delta))$.
\end{proof}

\subsection*{Subroutine for discovering a new minimal element}
Let $S \subseteq A$ be a subset of our poset.
We now combine the algorithms $\DA$ and $\FNDB$ into 
a single routine that discovers, with constant probability,
a minimal element that is not already present in $S$.

The task of $\FNDB$ is to provide a good starting point for the descent
procedure. 
Indeed, $\FNDB$ will output, with constant probability,
a point such that no element in $S$ lies below it.
$\DA$ can then
reach a minimal element outside $S$.

For a subset $S \subseteq A$, we write 
\begin{align*}
    m(S) := \#(S \cap \Min{A})
\end{align*}
for the number of minimal elements of $A$ contained in $S$.

\begin{algo}[$\IME$]
    \label[algorithm]{alg:find_minimal_element}
    Given a poset $(A, \preceq)$ and $S \subseteq A$.
    \begin{enumerate}[label=(\arabic*)]
        \item 
            Run $\FNDB[S]$ and let $x$ be its output.
        \item
            If $x \neq \none$, set $S \gets S \cup \menge{{\DA[x][1/4]}}$.
            If $x = \none$, do nothing.
        \item Return $S$.   
    \end{enumerate}
\end{algo}
There are two potential sources of error. 
First, $\FNDB$ may fail to return an element of $R(S)$. 
Second, even if it returns such an element, 
$\DA$ may return a nonminimal element, 
which is then inserted into $S$.
The next lemma addresses both sources of error and shows that,
if there are undiscovered minimal elements left,
then the above algorithm 
will find a new minimal element with constant probability.
\begin{lemma}
    \label[lemma]{lem:find_minimal_element}
    Let $S \subseteq A$ and $m(S) < \#\Min{A}$. 
    Let $S'$ be the output of 
    \Cref{alg:find_minimal_element} on input $S$. We have 
    $\Prob{m(S') = m(S) + 1} \geq 1/2$,
    and there is a constant $c > 0$ such that
    the expected number of queries used during the execution
    is at most 
    \begin{align*}
        c \left(\sqrt{\frac{N(\#S+1)}{\#(\Min{A} \setminus S)}} + \sqrt{N}\right).
    \end{align*}
\end{lemma}

\begin{proof}
    Since there are minimal elements not already contained in $S$, 
    we have $R(S) \neq \emptyset$.
    \Cref{lem:residual_search} tells us that 
    $\FNDB(S) \in R(S)$ with probability at least $2/3$
    while using 
    $O(\sqrt{\frac{N(\#S+1)}{\#R(S)}})$ queries
    in expectation.
    Note that $\Min{A} \setminus S \subseteq R(S)$
    so $O(\sqrt{\frac{N(\#S+1)}{\#(\Min{A} \setminus S)}})$
    is also a query bound.
    \Cref{lem:descent-amplified} tells us 
    that the subsequent $\DA$ will 
    output a minimal element with probability at least $3/4$
    while using $O(\sqrt{N})$ queries in expectation.
    Together, we obtain a success probability of at least $1/2$
    and the desired query bound 
    for \Cref{alg:find_minimal_element}.
\end{proof}


\subsection*{Subroutine for discovering every minimal element}
The natural next step now is to perform repeated runs 
of $\IME$ until every minimal element is found.
There are, however, two difficulties that arise and need to 
be addressed.
First, we do not know how many repetitions are required 
as we do not know $h = \#\Min{A}$ in advance.
Naively performing $O(N)$ repetitions would exceed our 
desired upper bound.
Second, $\IME$ may insert a nonminimal element 
and we need a way to identify and remove it.

The following algorithm is a first step towards 
solving the first difficulty. 
It performs repeated application 
of $\IME$ while using a control parameter.
This parameter controls both
the number of repetitions ($L$ in \Cref{alg:find_candidates})
and the number of performed queries ($B$ in \Cref{alg:find_candidates}).
The subsequent lemma shows that,
if the control parameter is chosen slightly above $h$,
every minimal element will be found 
with high probability while being consistent 
with our desired upper bound on query complexity.
We will show later how to choose 
this parameter slightly above $h$ without knowing $h$.

\begin{algo}[$\FAME$]
    \label[algorithm]{alg:find_candidates}
    Given a poset $(A, \preceq)$ and $H \in \N$.
    \begin{enumerate}
        \item 
            Set $S \gets \emptyset$, 
            $N \gets \#A$.
        \item
            Let $K \in \N_0$ be a sufficiently large constant, 
            to be chosen in the proof of \Cref{lem:find_candidate}.
        \item
            Set $L \gets KH$ and 
            $B \gets \lceil KH\sqrt{N}\rceil$.
        \item 
            Initialize query counter $q \gets 0$.
        \item 
            Perform the following for $L$ rounds in total.
            \begin{enumerate}[label=(\alph*)]
                \item 
                    Set $S \gets \IME[S]$ while simultaneously keeping 
                    the query counter updated.
                \item 
                    If the $B$-th query is made, return the current $S$.
            \end{enumerate}
        \item 
            Return the current $S$.
    \end{enumerate}
\end{algo}

\begin{lemma}
    \label[lemma]{lem:find_candidate}
    If the input $H$ in \Cref{alg:find_candidates} is 
    chosen such that $h \leq H$, then 
    $\Prob{\Min{A} \subseteq \FAME[H]} \geq 0.99.$
    For every $H \in \N$, \Cref{alg:find_candidates}
    uses $O(H\sqrt{N})$ queries and outputs a subset of size $O(H)$.
\end{lemma}

\begin{proof}
    The statements on the query bound and the size of the output 
    follow immediately from the definition of 
    \Cref{alg:find_candidates}.

    Assume $h \leq H$. 
    Let $p:= 1/2$ and let $c>0$ be the constant from 
    \Cref{lem:find_minimal_element}.    
    We will show that the probability of returning a set that does not 
    contain all minimal elements is at most $0.01$.
    There are exactly two reasons for why such a set may be 
    returned, corresponding to the two 
    parameters $L$ and $B$.
    First, the number of rounds $L$, or second, the query budget $B$ may be 
    exhausted without seeing every minimal element.
    We bound the two
    probabilities separately
    and then apply the union
    bound.

    Set $S_0 := \emptyset$.
    For $1 \leq l \leq L$, 
    let the random variable $S_l$ denote the set $S$ after round $l$,
    and let $M_l := \#(S_l \cap \Min{A})$.

    For $1 \leq l \leq L$
    and $0 \leq m < h$, 
    consider the events 
    \begin{align*}
        E_{l,m} := \menge{\text{round $l$ is initiated}}
        \cap \menge{M_{l-1} = m},
    \end{align*}
    and 
    \begin{align*}
        D_{l,m} := E_{l,m} \cap 
        \left(
            \menge{M_l = m+1} \cup \menge{\text{round $l$ is interrupted}}
        \right).
    \end{align*}
    For fixed $m$, the events
    $D_{1,m},\ldots,D_{L,m}$
    are pairwise disjoint.
    \Cref{lem:find_minimal_element} tells us that 
    a new minimal element will be found with probability at least $p$, thus 
    \begin{align*}
        \Prob{D_{l,m}} \geq p \Prob{E_{l,m}}.
    \end{align*}
    Because the $D_{l,m}$ are pairwise disjoint, we have 
    \begin{align}
        \label{eq:prob_E_D}
        p\sum_{l=1}^{L}\Pr(E_{l,m})
        \leq\sum_{l=1}^{L}\Pr(D_{l,m})
        =\Pr\left(\bigcup_{l=1}^{L}D_{l,m}\right)
        \leq1,
    \end{align}
    for every $0 \leq m < h$.

    Let the random variable $V$ denote the number of rounds that 
    are initiated while minimal elements are still missing. 
    Markov's inequality and \cref{eq:prob_E_D} imply
    \begin{align*}
        \Prob{V \geq L}
        \leq \frac{\E(V)}{L} 
        = \frac{1}{L} \sum_{m=0}^{h-1} \sum_{l=1}^{L} \Prob{E_{l,m}}
        \leq \frac{h}{pKH}
        \leq \frac{1}{pK},
    \end{align*}
    where the last two inequalities follow from the definitions
    of the parameters and $h \leq H$.
    Thus, the probability that all $L$ rounds will be exhausted
    without seeing every minimal element is bounded by $1/(pK)$.

    Let $Q_l$ denote the number of queries performed during round $l$.
    Consider the random variable 
    \begin{align*}
        Q
        =\sum_{m=0}^{h-1} \sum_{l=1}^{L}
        \ind{E_{l,m}} \cdot Q_l.
    \end{align*}
    It describes the total number of queries 
    performed until $S$ first contains all minimal elements
    or the algorithm terminates, whichever occurs first.
    \Cref{lem:find_minimal_element} implies 
    $
    \E(Q_l\mid E_{l,m})
    \leq c\left(\sqrt{\frac{NL}{h-m}}+\sqrt N\right)
    $
    if $\Prob{E_{l,m}} > 0$.
    By the law of total expectation and \cref{eq:prob_E_D},
    we have 
    \begin{align*}
    \E(Q)
    &=\sum_{m=0}^{h-1}\sum_{l=1}^{L} \Pr(E_{l,m}) \E(Q_l\mid E_{l,m})
    \leq c\sum_{m=0}^{h-1} \left(\sqrt{\frac{NL}{h-m}}+\sqrt N\right)
    \sum_{l=1}^{L}\Pr(E_{l,m}) \\
    &\leq\frac cp\left(
    \sqrt{NL}\sum_{r=1}^{h}\frac1{\sqrt r}
    +h\sqrt N\right)
    \leq\frac cp\left(2\sqrt{NLh}+h\sqrt N\right)\\
    &\leq\frac cp(2\sqrt{K}+1)H\sqrt N,
    \end{align*}
    where we have used $r = h - m$ and 
    $\sum_{r=1}^{h}\frac1{\sqrt r} \leq2\sqrt h$.
    Again, Markov's inequality implies 
    \begin{align*}
        \Prob{Q\geq B}
        \leq\frac{\E(Q)}{B}
        \leq\frac{c(2\sqrt{K}+1)}{pK}.
    \end{align*}
    By the union bound, the overall error probability is at most
    \begin{align*}
        \frac{1}{pK}
        +\frac{c(2\sqrt{K}+1)}{pK}
        \in O(K^{-1/2}).
    \end{align*}
    Hence, choosing $K$ sufficiently large 
    ensures that the overall error probability is at most $0.01$.
\end{proof}

\subsection*{Subroutine for verification and cleanup}
The algorithm $\FAME$ outputs, with high probability,
a set that contains all minimal elements, 
provided that its input $H$ satisfies $h \leq H$.
Since $h$ is unknown to us,
our strategy will be to run 
$\FAME[H]$ on exponentially increasing $H$
and stop as soon as a set is returned 
that contains all minimal elements.
Thus, we need a way of recognizing
that every minimal element was found.
The following lemma shows that 
our subroutine $\FNDB$ can be used for this.

\begin{lemma}
    \label[lemma]{lem:verify}
    Let $S \subseteq A$ and $0 < \delta \leq 1/2$.
    There is an algorithm that, on 
    input $S$ and $\delta$, 
    outputs $1$ with probability at least $1 - \delta$ if $\Min{A} \subseteq S$,
    and outputs $0$ with probability at least $1 - \delta$ if $\Min{A} \nsubseteq S$.
    It uses $O(\sqrt{N(\#S+1)} \log(1/\delta))$ queries.
\end{lemma}

\begin{proof}
    The property $\Min{A} \subseteq S$ is equivalent to
    $R(S) = \emptyset$.
    Therefore,
    run $\FNDB(S)$ and let $x$ be its output.
    If $x = \none$, return $1$, otherwise return $0$.
    \Cref{lem:residual_search} says that 
    this will identify the property $R(S) = \emptyset$
    with probability at least $2/3$ and that
    $O(\sqrt{N(\#S+1)})$ queries are used.
    The assertion then follows from a standard amplifying argument.
\end{proof}
The algorithm described above will be denoted as 
$\Verify$.
A set $S$ satisfying $\Min{A} \subseteq S$
may still contain nonminimal elements.
To clean up $S$ and to remove every nonminimal element, 
we will use \Cref{alg:witness_search}.
Because it was designed to be efficient 
on problem instances with large Pareto fronts,
we will use it on the induced poset $(S, \preceq)$,
because $\Min{S}$ will be large relative to $S$ in general.
Note that the property $\Min{A} \subseteq S$ implies 
$\Min{A} = \Min{S}$, 
so this cleanup procedure will actually output $\Min{A}$
with high probability.

\subsection*{The final algorithm}
The idea for the final algorithm is to increase $H$ exponentially
and run \Cref{alg:find_candidates} on input $H$,
until the verification and cleanup procedures
certify the exact Pareto front.
Our previous analysis will 
guarantee that the probability 
of overshooting $h$ by a large amount is low,
so that the query count will be low in expectation.

\begin{algo}
    \label[algorithm]{alg:final}
    Given a poset $(A, \preceq)$.
    \begin{enumerate}[label=(\arabic*)]
        \item
            Set $N \gets \#A$ and $J \gets \lceil \log(N) \rceil$.
        \item 
            Perform the following for $j \in \menge{0, \ldots, J}$.
            \begin{enumerate}[label=(\alph*)]
                \item 
                    Set $H_j \gets \min \menge{2^j, N}$ 
                    and $\varepsilon_j \gets 1/(100(j+1)^2)$.
                \item 
                    Set $S \gets \FAME[H_j]$.
                \item 
                    If $\Verify[S][\varepsilon_j] = 1$, run \Cref{alg:witness_search}
                    on input $S$ and return its output.
            \end{enumerate} 
        \item 
            Return $\emptyset$.
    \end{enumerate}
\end{algo}

\begin{theorem}
    \label[theorem]{thm:final}
    On every input $A$, \Cref{alg:final} outputs $\Min{A}$ with 
    probability at least $0.95$. 
    Its expected number of queries to the partial order 
    is $O(h \sqrt{N})$.
\end{theorem}

\begin{proof}
    We first bound the probability of error.
    There are three events that can cause an erroneous return.
    First, the verification decision in (c) is wrong.
    Second, the cleanup procedure, that is, the 
    output of \Cref{alg:witness_search} in (c) is erroneous.
    Third, the algorithm reaches round $J$ and the set $S$
    does not contain every minimal element.
    We will bound the probability of each of the three events 
    separately. 
    Let $E_j$ be the event that round $j$ is initiated.

    \Cref{lem:verify} implies that 
    the probability of any verification error occurring is at most 
    \begin{align*}
        \sum_{j=0}^{J}\Prob{E_j}\varepsilon_j 
        \leq \frac{1}{100} \sum_{j=0}^{\infty} \frac{1}{(j+1)^2} \leq 0.02.
    \end{align*}
    \Cref{lem:find_candidate} bounds the probability 
    of reaching round $J$ and generating an $S$ that does not contain 
    every minimal element by $0.01\Pr(E_J)\leq0.01$.
    By \Cref{thm:witness_search_analysis}, the cleanup procedure 
    fails with probability at most $0.01$.
    The union bound implies an overall error probability of at most 
    $0.02 + 0.01 + 0.01 < 0.05$.

    Let $Q_j$ be the random variable counting the number 
    of queries during round $j$.
    Step (b) uses $O(H_j \sqrt{N})$ queries and it outputs a set 
    of size $O(H_j)$ according to 
    \Cref{lem:find_candidate}.
    The subsequent verification uses 
    $O(\sqrt{NH_j}\log(1/\varepsilon_j)) = O(H_j \sqrt{N})$ queries
    according to \Cref{lem:verify}.
    The last equation follows from 
    $\log(1/\varepsilon_j) \in O(\sqrt{j+1}) \subseteq O(\sqrt{H_j})$
    since $j+1 \leq 2^j \leq 2H_j$.
    The cleanup procedure uses at most $O(H_j^{3/2}) \subseteq O(H_j \sqrt{N})$
    queries according to \Cref{thm:witness_search_analysis}.
    Since $H_j \leq 2^j$, there is a constant $c_0$ such that 
    \begin{align*}
        \E(Q_j) \leq c_0 2^j \sqrt{N} \Prob{E_j}.
    \end{align*}

    We now show that $\Prob{E_j}$ is low if $j$ exceeds $\log(h)$.
    Let $j^{*} := \lceil \log(h) \rceil$. It is the first round $j$ satisfying
    $H_{j} \geq h$.
    Whenever a round $j$ with 
    $j^{*}\leq j < J$ starts, 
    \Cref{lem:find_candidate} implies that 
    step (b) produces a set containing all minimal elements 
    with probability at least $0.99$. 
    Given such a set, the verification step accepts it 
    with probability at least $1-\varepsilon_j\geq0.99$. 
    Hence
    \begin{align*}
        \Prob{E_{j+1}} \leq(1-0.99\cdot0.99) \cdot \Prob{E_j}
        \leq\frac14\Prob{E_j}.
    \end{align*}
    Iterating from $\Prob{E_{j^{*}}}\leq1$ gives
    $\Prob{E_{j^{*}+u}}\leq4^{-u}$
    for every $0\leq u\leq J-j^{*}$.
    For \(j<j^{*}\), we only need the bound \(\Pr(E_j)\leq1\). 

    Inserting these probabilities into the expectation gives 
    \begin{align*}
        \E\left(\sum_{j=0}^JQ_j\right)
        \leq c_0\sqrt N\left(
        \sum_{j=0}^{j^{*}-1}2^j+
        2^{j^{*}}\sum_{u=0}^{J-j^{*}}2^u4^{-u}
        \right)
        \leq3c_0\,2^{j^{*}}\sqrt N
        \in O(h\sqrt N),
    \end{align*}
    where the last inequality follows from \(h\leq2^{j^{*}}<2h\).
\end{proof}
\section{Output-sensitive lower bound}
\label{sec:lower_bounds}

\subsection*{Lower bound for finding the Pareto front}
In this section, we will discuss 
how to use the adversary theorem (\Cref{thm:adversary})
to prove a lower bound on $Q(N,h)$.

We first present a basic construction of decision problems that 
can be reduced to computing the Pareto front and that 
satisfy the hypotheses of the adversary theorem.

Let $N \geq 2$ and let $n,m \geq 1$ be two integers
satisfying $n + m = N$.
Consider two sets of abstract symbols, 
$B = \menge{b_1, \ldots,b_n}$ and $C = \menge{c_1, \ldots, c_m}$.
Let $E \in \menge{0,1}^{n \times m}$
be a zero-one matrix, with the additional property
that 
every column has at most one entry equal to one.
Define a partial order on the disjoint union $A := B \cup C$
by the construction from \Cref{sec:basics}, applied to the 
relation matrix in block form,
\begin{align}
    \label{eq:adversary_relation_matrix}
    X(E) := 
    \begin{pmatrix}
        I_n & E \\
        0 & I_m
    \end{pmatrix},
\end{align}
where $I_n$ and $I_m$ are identity matrices of size $n\times n$ and $m \times m$, 
respectively.
The minimal elements in the poset induced by $X(E)$ are precisely 
the elements in $B$, together with elements in $C$ 
that have no element in $B$ below them.
The latter correspond precisely to the columns of $E$ that are \emph{empty},
that is, columns containing only zeros. 
Therefore if $E$ has $k$ empty columns then 
$\#\Min{X(E)} = n + k$.

\begin{lemma}
    \label[lemma]{lem:adversary_calculation}
    Given integers $N\geq 2$ and $n,m \geq 1$ with $n+m=N$.
    Let $k \in \N$ with $1 \leq k \leq m$.
    Let $Y$, respectively $Z$, be the set of all matrices of the form 
    as in 
    \cref{eq:adversary_relation_matrix}
    with exactly $k$, respectively $k-1$, 
    empty columns in the $E$-block.
    Define a decision problem $f$ on $Y \cup Z$ by setting
    $f(X) = 1$ if $X \in Y$ and $f(X) = 0$ if $X \in Z$.
    Then, every quantum query algorithm $\A$ that computes $f$ with bounded error 
    satisfies 
    \begin{align*}
       \max_{X \in Y \cup Z}\tilde{T}_{\A}(X) 
       \geq c \sqrt{nk(m-k+1)},
    \end{align*}
    where $c$ is the constant from \Cref{thm:adversary}.
\end{lemma}

\begin{proof}
    We will show that the requirements of the adversary theorem
    are satisfied.
    Choose $Y, Z$ and $f$ as above.
    The relation $R \subseteq Y \times Z$ is defined by $(y,z) \in R$
    if and only if $z$ is obtained from $y$ by changing a single entry
    in an empty column of its $E$-block to $1$, 
    leaving all other entries unchanged.
    For each $y\in Y$, the empty column can be chosen in $k$,
    and the row in $n$, ways. 
    Every choice produces a different matrix in $Z$, 
    thus $\alpha=nk$. 
    Each matrix in $Z$ has $m-k+1$ nonempty columns.
    Each column contains at most one entry equal to one,
    thus changing this entry to zero gives
    $m-k+1$ different elements of $Y$,
    thus $\alpha'=m-k+1$. 
    Let $(y,z) \in R$ and let $i$ be a matrix position 
    such that $y_i \neq z_i$.
    Since two related matrices differ in exactly one entry, 
    we have $l_{y,i} = l_{z,i} = 1$, hence $\beta = 1$.
    The assertion now follows from \Cref{thm:adversary}.
\end{proof}

Our strategy for proving a lower bound is to reduce 
the decision problem in the above lemma 
to the problem of finding the Pareto front.
There are, however, two subtleties that prevent 
the following naive reduction:
on input $X \in Y \cup Z$,
calculate $\Min{X}$ and inspect its cardinality.
If it is equal to $n+k$, return $1$, otherwise return $0$.

First, \Cref{lem:adversary_calculation} provides 
a statement on worst-case (with respect to the algorithm's randomness)
and not on expected query complexity.
Second, our lemma 
proves the existence of a hard problem instance that lives in $Y \cup Z$.
However, 
to bound
$Q(N, h)$ from below, 
we need to show that for every algorithm there is an input in $Y$
on which the expected number of queries is large.
The next lemma addresses both concerns simultaneously 
by constructing a reduction that circumvents these problems.

\begin{lemma}
    \label[lemma]{lem:adversary_lemma}
    Let $Y,Z$ and $f$ be as above.
    Let $\A \in \Alg{N}$, that is, an algorithm 
    that calculates the Pareto front with bounded error.
    Then 
    \begin{align*}
       \max_{X \in Y }T_{\A}(X) 
       \geq c' \sqrt{nk(m-k+1)},
    \end{align*}
    for a constant $c'>0$.
\end{lemma}

\begin{proof}
    Let $W:= \max_{X \in Y }T_{\A}(X)$.
    We will construct a reduction that uses $W$ as a parameter.

    First, we amplify the success probability of $\A$
    by repeated execution and majority voting.
    Let $r$ be a sufficiently large odd integer.
    Define a new algorithm $\A'$ by repeating $\A$ independently
    $r$ times and returning the set that occurred at least 
    $r/2$ times (or an arbitrary set if no such set exists).
    By a standard amplification argument, $r$ can be chosen 
    such that the error probability of $\A'$ is at most $1/10$.

    Let $Q$ be the random variable counting the number of 
    queries in $\A'$. 
    For every $X \in Y$, we have $\E(Q) \leq rW$ by linearity 
    of expectation.

    To arrive at the final reduction, 
    we will introduce an additional rule 
    regarding the query budget.
    For this, set $T:=\lfloor 10rW \rfloor$.
    Define a new algorithm $\A''$ as follows:
    on input $X \in Y \cup Z$,
    run $\A'$, but terminate the execution
    and return $0$ as soon as query number $T+1$ is attempted.
    If $\A'$ halts within $T$ queries and outputs the set $S$,
    return $1$ if $\#S = n+k$ and return $0$ otherwise.

    On input $X \in Y$, the algorithm $\A''$ can err only 
    if $\A'$ returns the wrong set 
    or if the execution is terminated because of the query budget 
    restriction. 
    We have shown above that $\A'$ can be wrong with probability
    at most $1/10$, and Markov's inequality implies 
    \begin{align*}
        \Prob{Q > T} \leq \frac{\E(Q)}{T+1} 
        \leq \frac{rW}{\lfloor 10rW \rfloor + 1}
        \leq \frac{1}{10},
    \end{align*}
    thus the execution is terminated with probability at most $1/10$.
    Together, $\A''$ will be wrong on input $X \in Y$ 
    with probability at most $1/5$.

    On input $X \in Z$, a terminated execution will 
    give the correct answer, 
    thus only an erroneous result from $\A'$ will 
    lead to an erroneous result from $\A''$,
    again, occurring with probability at most $1/10$.

    Therefore, algorithm $\A''$ decides $f$ with bounded error 
    and uses at most $10rW$ queries.
    \Cref{lem:adversary_calculation} implies
    \begin{align*}
        10rW
        \geq c \sqrt{nk(m-k+1)},
    \end{align*}
    which proves the assertion
    with $c':=c/(10r)$.
\end{proof}

We are now ready to prove the lower bound on $Q(N,h)$.

\begin{proof}[Proof of \Cref{thm:lower_bound}]
    For $2\le h\le N$, choose
    $n=\lfloor h/2\rfloor$, $k=\lceil h/2\rceil$ and  
    $m=N-n$.
    Then $n\ge1$, $m\ge1$ and $1\le k\le m$.
    Substituting these quantities in 
    \Cref{lem:adversary_lemma} implies 
    the existence of a hard problem instance 
    that requires an expected number of 
    $\Omega(h \sqrt{N-h+1})$ queries.
    The case $h=1$ follows immediately from the quantum lower bound in \cite{boyer1998tight}.
\end{proof}

As mentioned previously, 
the analogous classical bounded-error
expected query complexity is $\Theta(Nh)$.
We want to give a short argument for this.

\begin{proposition}
    Let $N \geq 2$ and $1 \leq h \leq N$. 
    Let $R(N,h)$ be the classical 
    analogue of $Q(N,h)$.
    Then we have $R(N,h) = \Theta(Nh)$.
\end{proposition}

\begin{proof}
    First, the upper bound follows from~\cite{clarkson1994}.
    For the lower bound, consider the construction
    in \cref{eq:adversary_relation_matrix} 
    with $n=\lceil h/2\rceil$ and $m=N-n$,
    now allowing arbitrary Boolean matrices $E$.
    Since the number of minimal elements in the poset induced by $X(E)$ equals $N$ 
    minus the number of nonempty columns of $E$, 
    evaluating $\mathrm{EXACT}_{N-h}\circ\mathrm{OR}_n$ 
    reduces to determining whether this poset has exactly $h$ minimal elements.
    Here, $\mathrm{EXACT}_{N-h}$ tests whether
    exactly $N-h$ of its $m$ input bits are equal to one.
    Since this function has randomized query complexity
    $\Theta(m)$, the composition theorem in 
    \cite{ABK16}, Theorem 5,
    yields a lower bound of $\Omega(nm)=\Omega(Nh)$.
    The truncation argument of \Cref{lem:adversary_lemma}
    can be used to transfer this bound
    to the expected query complexity on inputs
    with exactly $h$ minimal elements.
\end{proof}

\subsection*{Lower bound for counting minimal elements}
The reduction in the proof of \Cref{lem:adversary_lemma}
used $\A$'s ability to calculate the Pareto front $\Min{X}$ merely 
to determine its cardinality $\# \Min{X}$.
Thus, if we replace $\A$ with an algorithm that 
only counts the number of minimal elements,
rather than explicitly finding them, 
the same reduction to the hard decision problem can be applied.
We therefore arrive at the same lower bound for 
the problem of counting minimal elements.

\begin{theorem}
    \label[theorem]{thm:lower_bound_counting}
    The output-sensitive expected quantum query complexity
    for counting the points on the Pareto front of a poset is
    $\Omega(h \sqrt{N-h+1})$.
\end{theorem}

\begin{proof}
    For $h > 1$ use the same arguments as in the proof of 
    \Cref{lem:adversary_lemma},
    but replacing the algorithm finding the Pareto front 
    with an algorithm counting the points on a Pareto front.

    For $h=1$, choose $n=k=1$ 
    and $m=N-1$ in Lemma 6.1 and repeat the argument in the proof of Lemma 6.2 
    with $W:=\max_{X\in Z} T_{\mathsf A}(X)$, returning $1$ instead of $0$ 
    upon exceeding the query budget.
\end{proof}

\begin{proof}[Proof of \Cref{thm:theta_bound_counting}]
    Since every algorithm for finding the Pareto front can also be used 
    to determine its size, the upper bounds from the previous sections 
    also hold for the counting problem, 
    thus implying the tight bound of $\Theta(h \sqrt{N-h+1})$.
\end{proof}

\subsection*{Lower bound for finding the Pareto front when its size is known}
We will now show that providing $h$ as additional information to 
an algorithm does not simplify the problem of finding 
the Pareto front.
Our strategy again relies on the adversary theorem. 
In the previous decision problem, 
the difficulty was in distinguishing between 
posets with different values of $h$. 
We now consider a decision problem in which the posets that are hard to distinguish
share the same $h$, 
so that knowing $h$ in advance offers no advantage.

First, we define what it means for a quantum query algorithm to 
receive $h$ as additional information.
Recall from \Cref{sec:basics} that a quantum query algorithm 
starts its computation in the state $\ket{0}$
and applies a sequence of unitaries
interleaved with calls to the oracle.
In the new model,
the computation begins in the state $\ket{h}\ket{0}$,
where the first register contains the binary encoding of $h$.
The oracle acts trivially on $h$'s register,
whereas all other aspects of the computational model remain unchanged.
In particular, we make no restrictions on how the unitaries use $h$.
We denote by $\Algn{N}$ the set of all such quantum query algorithms $\A$
satisfying
\begin{align*}
    \Prob{\A(X,h) = f_N(X)} \geq \frac{2}{3}
\end{align*}
for all $1 \leq h \leq N$ and $X \in \PO[N][h]$
and define the corresponding output-sensitive quantum query complexity as 
\begin{align*}
    Q'(N,h) := \inf_{\A \in \Algn{N}} \max_{X \in \PO[N][h]} T_{\A}(X,h).
\end{align*}

To construct the hard decision problem,
consider again matrices $X(E)$ of the form as in \cref{eq:adversary_relation_matrix}.
Let $k \in \N$ with $1 \leq k < m$.
We will impose an additional restriction and 
only consider matrices $X(E)$ where 
the $E$-block contains exactly $k$ empty columns.

Recall the sets $B = \menge{b_1, \ldots, b_n}$
and $C = \menge{c_1, \ldots, c_m}$ indexing the rows and columns 
of the $E$-block, where $n+m = N$.
We will split $C$ in half and write 
$C = C_L \cup C_R$ as a disjoint union 
of the \emph{left part} and \emph{right part},
where the left part $C_L$ consists of the 
first $\lfloor m/2 \rfloor$ elements, and
the right part $C_R$ contains the remaining $\lceil m/2 \rceil$
elements.

For a matrix $E \in \menge{0,1}^{n \times m}$, we write 
\begin{align*}
    s(E) := \#\Menge{c \in C_L}{\text{the column corresponding to $c$ in $E$ is empty}}
\end{align*}
for the number of empty columns in the left part of $E$.
The two sets $Y$ and $Z$ from the adversary theorem
will be defined as
\begin{align*}
    Y := \Menge{X(E)}{s(E)\equiv 0 \Mod{2}}, 
    \quad 
    Z := \Menge{X(E)}{s(E)\equiv 1 \Mod{2}}.
\end{align*}
Thus the problem instances in $Y$ and $Z$ share the same 
number of minimal elements, 
but they differ in a parity condition.
The relation $R \subseteq Y \times Z$ is defined by 
setting $(y,z) \in R$ if and only if 
the matrix $z$ can be obtained from the matrix $y$ 
by doing the following operation:
in the $E$-block of $y$, 
choose a nonempty column $c$ and an empty column $c'$ 
belonging to the opposite half. 
Then, replace the unique $1$ in column $c$ by $0$ 
and set an entry in an arbitrary row of column $c'$ to $1$, 
leaving all other entries unchanged.

The decision problem  $f$ is defined on $Y \cup Z$ by 
setting $f(X) = 1$ if $X \in Y$ and $f(X) = 0$ if $X \in Z$. 

\begin{lemma}
    \label[lemma]{lem:adversary_calculation_known_h}
    Let $Y,Z$ and $f$ be as above.
    Then, every quantum query algorithm $\A$
    that computes $f$ with bounded error
    satisfies 
    \begin{align*}
       \max_{X \in Y \cup Z}\tilde{T}_{\A}(X) 
       \geq \frac{c}{2} \sqrt{nk(m-k)},
    \end{align*}
    where $c$ is the constant from \Cref{thm:adversary}.
\end{lemma}

\begin{proof}
    We want to show that the parameters $\alpha, \alpha'$ and $\beta$
    from the adversary theorem can be chosen as
    \begin{align*}
        \alpha = \alpha' = \frac{nk(m-k)}{2}, \quad 
        \beta = nk(m-k).
    \end{align*}
    Let $X(E) \in Y \cup Z$ and write $s:=s(E)$.
    Let $t_L$ and $t_R$ 
    denote the numbers of nonempty columns in the left and right halves of $E$, 
    respectively. 
    We have
    $
    t_L=\left\lfloor\frac m2\right\rfloor-s$
    and
    $t_R=\left\lceil\frac m2\right\rceil-(k-s)$.
    There are $t_L(k-s)$ 
    ways to choose a nonempty column in the left half and 
    an empty column in the right half.
    Similarly, there are $t_Rs$ 
    ways to choose a nonempty column in the right half 
    and an empty column in the left half.
    In both cases, the row of the newly inserted $1$-entry 
    can be chosen in $n$ ways.
    Therefore, the number of matrices related to $X(E)$ is 
    $n(t_L(k-s)+t_Rs)$.
    We want to give a lower bound 
    on this quantity that does not depend on $t_L$ or $t_R$.

    By simply rearranging the terms, 
    we have 
    $(t_L + s) + (t_R + k - s) = m = (t_L + k -s) + (t_R + s)$.
    But the two summands on the left-hand side 
    differ by at most one,
    so convexity of $x \mapsto x^2$ implies 
    \begin{align*}
        (t_L + s)^2 + (t_R + k - s)^2 \leq (t_L + k -s)^2 + (t_R + s)^2.
    \end{align*}
    An easy calculation (expanding, canceling terms, rearranging)
    yields 
    \begin{align*}
    t_Ls+t_R(k-s)\leq t_L(k-s)+t_Rs,
    \end{align*}
    and further 
    \begin{align*}
        k(m-k)
        =(s+(k-s))(t_L+t_R)
        \leq 2 (t_L(k-s)+t_Rs),
    \end{align*}
    showing that $\alpha$
    can indeed be chosen as asserted.
    This also 
    shows the assertion on $\alpha'$
    as the operation defining $(y,z) \in R$ is reversible.

    For the statement on $\beta$,
    let $(y,z)\in R$ and let $i$ 
    be a matrix position such that $y_i\neq z_i$
    (this implies that $i$ belongs to the $E$-block).

    If $y_i=1$ and $z_i=0$, 
    then every matrix related to $y$ 
    that differs from $y$ at position $i$ 
    must be obtained by moving precisely this $1$-entry 
    to an empty column in the opposite half.
    There are at most $k$ such columns, 
    and the destination row can be chosen in $n$ ways,
    hence $l_{y,i}\leq nk$.
    Further, $z_i=0$ means that the column containing position $i$ is empty. 
    Every matrix related to $z$ that differs from $z$ 
    at position $i$ must therefore be obtained by moving a $1$-entry
    from a nonempty column in the opposite half to position $i$. 
    Since there are $m-k$ nonempty columns in total, we have
    $l_{z,i}\leq m-k$.

    If $y_i=0$ and $z_i=1$, 
    the same argument with the roles of $y$ and $z$ 
    interchanged yields $l_{y,i}\leq m-k$ and $l_{z,i}\leq nk$. 
    In both cases, we have
    \begin{align*}
        l_{y,i}l_{z,i}\leq nk(m-k),
    \end{align*}
    showing the assertion regarding $\beta$.
\end{proof}

The transition from the worst-case lower bound,
given by the adversary method, 
to a lower bound for the expected query complexity 
proceeds analogously to the previous section.

\begin{proof}[Proof of \Cref{thm:tight_bound_known_h}]
    The upper bound follows from \Cref{cor:tight_bound_on_finding}, 
    since an algorithm can simply ignore the additional information on $h$.
    
    For the lower bound, assume first that \(2\leq h<N\) and choose
    $n=\left\lfloor\frac h2 \right\rfloor$,
    $k=\left\lceil\frac h2\right\rceil$ and 
    $m=N-n$.
    Then \(n\geq1\), \(1\leq k<m\) and \(m-k=N-h\). 
    Moreover, \(Y\cup Z\subseteq\mathcal{PO}(N,h)\).

    Let $\A\in \Algn{N}$ and set
    $W:=\max_{X\in\PO[N][h]}T_{\A}(X,h)$.
    We now define a new algorithm $\mathsf{B}$ 
    that lives in our initial query model from 
    \Cref{sec:basics} (so we can use the adversary theorem),
    and solves the decision problem considered above with bounded error.
    On input $X\in Y\cup Z$, 
    simulate
    the computation of $\A$, 
    which always starts 
    in the state $\ket{n+k}\ket{0}$, by
    incorporating the preparation of the state $\ket{n+k}\ket{0}$
    into the first 
    unitary of $\mathsf{B}$.
    This is possible since $n+k$ is independent of the particular input 
    $X\in Y\cup Z$.
    Proceed by calculating the output $S$ of $\A$ and returning 
    $1$ if $\#(S\cap C_L)$ is even and $0$ otherwise.
    We can now use the same 
    amplification and truncation argument as in the proof 
    of \Cref{lem:adversary_lemma}. 
    With this construction,    
    the new algorithm (after amplification and truncation) 
    computes $f$ 
    with bounded error and uses $O(W)$ queries in the worst case.
    \Cref{lem:adversary_calculation_known_h} therefore implies 
    $W\in\Omega(\sqrt{nk(m-k)})=\Omega(h\sqrt{N-h+1})$.

    The case $h=1$ 
    follows immediately by a reduction to a result 
    from \cite{boyer1998tight},
    which is referred to in the reference 
    as the
    \emph{quantum lower bound for unstructured search with a unique marked element}.   
    For any bitstring $x\in\{0,1\}^N$ 
    of Hamming weight one, 
    the relation matrix defined by $X_{i,j}=x_i\lor\ind{\menge{i=j}}$ 
    has the marked element as its unique minimum, 
    and each comparison query can be simulated using at most two queries to $x$.
\end{proof}
\section*{Acknowledgments}
\label{sec:acknowledgments}
During the preparation of this manuscript,
the author used ChatGPT (OpenAI) for linguistic refinement and stylistic improvements.
The author takes full responsibility for the final manuscript.


\printbibliography

\end{document}